\pdfoutput=1
\documentclass[conference]{IEEEtran}
\IEEEoverridecommandlockouts

\usepackage{cite}
\usepackage{amsmath,amssymb,amsfonts}
\usepackage{graphicx}
\usepackage{textcomp}
\usepackage{xcolor}
\usepackage{booktabs}
\usepackage{tabularx}
\usepackage{xspace}
\usepackage{pifont}
\usepackage{tikz}
\usepackage{placeins}

\newcommand{\us}{\ensuremath{\,\mu\mathrm{s}}\xspace}
\newcommand{\ns}{\ensuremath{\,\mathrm{ns}}\xspace}
\newcommand{\tR}{\ensuremath{t_R}\xspace}
\newcommand{\sysname}{HBFound\xspace}
\newcolumntype{Y}{>{\raggedright\arraybackslash}X}
\DeclareRobustCommand{\cfull}{\tikz[baseline=-0.6ex]\fill (0,0) circle (2.1pt);}
\DeclareRobustCommand{\cnone}{\tikz[baseline=-0.6ex]\draw[line width=0.5pt] (0,0) circle (2.1pt);}
\DeclareRobustCommand{\chalf}{\tikz[baseline=-0.6ex]{\fill (0,-2.1pt) arc (-90:90:2.1pt) -- cycle;
  \draw[line width=0.5pt] (0,0) circle (2.1pt);}}
\makeatletter
\let\@IEEEmakecaptiondefault\@makecaption
\long\def\@makecaption#1#2{\ifx\@captype\@IEEEtablestring
  \footnotesize\bgroup\par\centering\@IEEEtabletopskipstrut{\normalfont\footnotesize #1.}\nobreakspace
  {\normalfont\footnotesize\scshape #2}\par\addvspace{0.5\baselineskip}\egroup\@IEEEtablecaptionsepspace
  \else\@IEEEmakecaptiondefault{#1}{#2}\fi}
\makeatother

\begin{document}
\bstctlcite{IEEEexample:BSTcontrol}

\makeatletter
\def\@IEEEauthorblockconfadjspace{-1.2em}
\makeatother
\title{HBFound: Rebuilding the Foundations of HBF\\for Next-Generation AI Infrastructure}

\author{\IEEEauthorblockN{Weikai Xu\textsuperscript{1,$*$}, Meng Li\textsuperscript{2}, Yuan Xie\textsuperscript{1}}
\IEEEauthorblockA{\textsuperscript{1}The Hong Kong University of Science and Technology, Hong Kong, China; \textsuperscript{2}Peking University, Beijing, China\\
\textsuperscript{$*$}Corresponding author: eexuweikai@ust.hk}}

\IEEEaftertitletext{\vspace{-12pt}}
\maketitle

\begin{abstract}
As large language models (LLMs) continue to scale, both memory capacity and bandwidth have become critical to efficient LLM serving.
High Bandwidth Flash (HBF) bridges this gap by offering bandwidth approaching that of high-bandwidth memory with far higher capacity.
However, existing HBF studies inherit the fixed page-read latency assumption of SSDs, which demands impractical plane parallelism while overlooking the state-dependent 3D NAND locality and shared-issue multi-plane dynamics exposed by the wide interface of HBF, thereby biasing both architectural conclusions and optimization directions for LLM serving.
To address these challenges, we propose \sysname, a cross-layer framework that rebuilds the foundations of HBF from unique 3D NAND flash device characteristics up to the LLM serving system.
\sysname captures geometry- and history-dependent 3D NAND read behaviors to build a silicon-grounded simulator (HSim), which models each read by the retained wordline and block state, while charging each parallel multi-plane read group by its slowest page.
On top of HSim, \sysname co-designs an LLM-aware layout that keeps successive pages block-local within full read groups, together with device-aware locality scheduling (DALS) in the base die that charges each request flow by its marginal command latency and reorders reads
only when doing so shortens the critical path.
Evaluations on both model weights and KV caches from vLLM and SGLang demonstrate that access history alone shifts completion time by 5--8$\times$ under identical page balance, placement alone shifts bandwidth by up to 24$\times$, and gated DALS in \sysname boosts HBF bandwidth by up to 2.72$\times$ over FIFO, establishing a rigorous foundation for HBF-based next-generation AI infrastructure.%
\end{abstract}

\section{Introduction}\label{sec:intro}

\begin{figure}[t]
  \centering
  \includegraphics[width=\columnwidth]{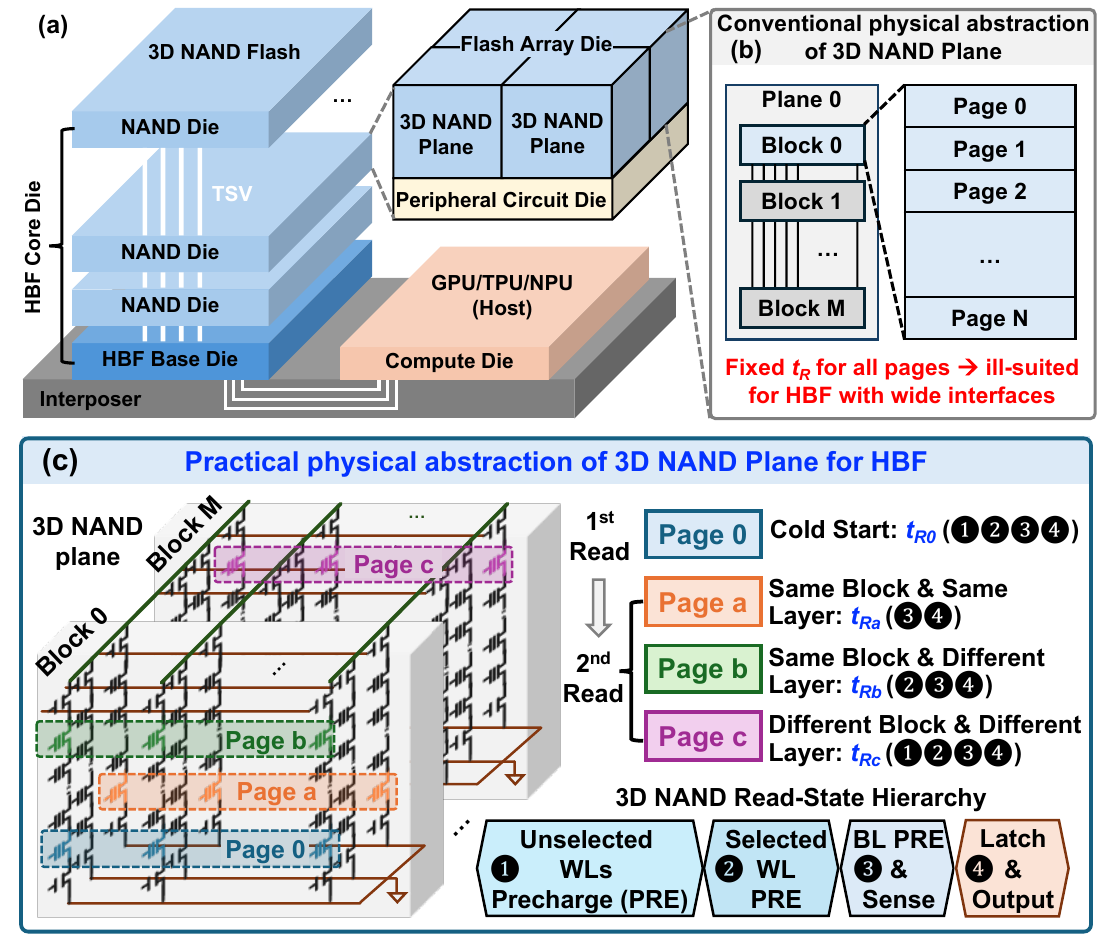}
  \vspace{-20pt}
  \caption{HBF organization and read-service abstraction.  (a)~HBF package.
  (b)~Conventional fixed-\tR plane model.  (c)~History-aware model, where a read
  reuses the preparation left by the previous read of its bank.}
  \vspace{-15pt}
  \label{fig:3d-nand-read-path}
\end{figure}

As large language models (LLMs) evolve from dense to massive mixture-of-experts (MoE) models with ever-longer context windows, surging model weights and key-value (KV) caches increasingly exceed high-bandwidth memory (HBM) capacity while leaving decoding heavily bandwidth-bound.
High Bandwidth Flash (HBF) aims to bridge this gap by stacking 3D NAND dies on a base die and co-packaging the stack with the host xPU behind a wide, package-local link (Fig.~\ref{fig:3d-nand-read-path}a).
This architecture promises bandwidth approaching that of HBM with far higher capacity~\cite{hbf-overview-computer26,hbf-directions-arxiv26}, making HBF a key candidate for next-generation AI infrastructure.

Accordingly, numerous studies have explored HBF for LLM serving, deploying dense model weights~\cite{h3-cal26,flashaccel-arxiv26}, MoE experts~\cite{dash-arxiv26,hbf-applications-arxiv26}, KV caches~\cite{hbf-sucks-arxiv26,hbf-kv-cal26,hbflex-arxiv26,sparsehbf-arxiv26,hbfweave-arxiv26}, and vector indexes~\cite{haven-arxiv26} onto HBF while investigating optimizations across hardware architecture, memory management, and system scheduling~\cite{h3-cal26,flashaccel-arxiv26,dash-arxiv26,hbf-applications-arxiv26,hbf-sucks-arxiv26,hbf-kv-cal26,hbflex-arxiv26,sparsehbf-arxiv26,hbfweave-arxiv26,haven-arxiv26,hma-cal26,hbf-pooling-cal26,exploring-hbf-cal26,memexplorer-arxiv26}.
However, they share a fundamental assumption inherited from conventional SSDs that every page read costs a fixed access latency (\tR), such that bandwidth scales with the number of planes alone (Fig.~\ref{fig:3d-nand-read-path}b).
With $N$ planes reading concurrently, each returning a $P$-byte page every $t_R$, HBF delivers a bandwidth of $N \cdot P/t_R$.
Even under an optimistic fast-NAND configuration of 4-KiB pages and a fixed 4\us \tR~\cite{xlflash-jssc21,flashaccel-arxiv26}, reaching the 3.072-TB/s read bandwidth targeted by the Open Compute Project (OCP) HBF specification~\cite{ocp-hbf07} requires $N=3{,}000$,
about 190 planes per die even in a 16-die stack.
Such parallelism is impractical for 3D NAND dies, which integrate only 4--16 planes~\cite{kioxia-bics8-pr23,micron-232layer22,sako-8plane-vlsi23,xlflash-jssc21}.
Consequently, current studies build their assumptions and optimizations without a faithful model of the HBF device, which biases both their conclusions and the optimization directions.

In fact, a fixed \tR suffices only for interface-bound devices such as SSDs, whose narrow host interface and deep queues hide media-level latency differences~\cite{mqsim-fast18,sprinkler-hpca14,flin-isca18}, whereas the wide interface of HBF leaves the NAND array as the bottleneck.
Each plane, called a \emph{bank} in HBF, retains the read preparation of its last access, making same-wordline (WL) and same-block reads an order of magnitude faster than cross-block reads, while banks within a die share command issue (Fig.~\ref{fig:3d-nand-read-path}c).
However, existing studies overlook these characteristics, posing key challenges for HBF-based LLM serving.
\textbf{\emph{Challenge~1:}} Existing fixed-\tR models cannot evaluate HBF service faithfully, rating layouts with equal page balance identically despite wide bandwidth gaps driven by retained bank state and the slowest page of each multi-bank command (\emph{cohort}).
\textbf{\emph{Challenge~2:}} State-oblivious placement fails to align LLM access patterns, such as layer order and expert routes, with retained NAND state and triggers costly cross-block reads, while reordering solely for locality risks splitting cohorts and degrading bandwidth.
\textbf{\emph{Challenge~3:}} Runtime-oblivious system evaluation fails to capture end-to-end serving bottlenecks, as request arrivals and host-interface constraints can bound delivered bandwidth below achievable NAND-array throughput, which limits effective HBF scaling and deployment.

To address these challenges, we propose \sysname, a cross-layer framework spanning 3D NAND service modeling, architectural co-design, and runtime-aware system optimization to rebuild the HBF foundation for LLM serving.
The contributions of this work are as follows:
\begin{itemize}
\item \textbf{Geometry- and history-dependent service modeling.}
We propose a silicon-grounded service model and simulator, dubbed HSim, which charges each read by its bank's retained WL and block state and each cohort by its slowest member on the critical die, while scaling block-reopening cost with 3D NAND geometry, enabling faithful evaluation of HBF service.
\item \textbf{LLM-aware placement and scheduling.}
We co-design an LLM-aware layout keeping successors block-local in full cohorts and base-die device-aware locality scheduling (DALS) with marginal latency charging and critical-die reorder gates, reusing retained NAND state without sacrificing multi-bank parallelism.
\item \textbf{Runtime-aware system design and scaling insights.}
We co-optimize end-to-end serving by coupling a bandwidth envelope that separates NAND-array service from arrival and interface limits with coactivation-aware expert placement and post-router prefetching, boosting system efficiency and guiding multi-stack scaling.
\item Comprehensive evaluation shows that access history alone changes completion time by 5--8$\times$ at identical page balance, and that DALS matches an exhaustive-order oracle and improves HBF bandwidth by up to 2.72$\times$ over FIFO.
By correcting the device model beneath HBF studies, \sysname rebuilds a sound foundation for HBF-based next-generation AI infrastructure.
\end{itemize}

\section{Background and Motivation}\label{sec:background}

\subsection{HBF Organization and 3D NAND Reads}\label{sec:bg}

In an HBF stack, NAND core dies connect through TSVs to a base die that hosts the host interface and controller (Fig.~\ref{fig:3d-nand-read-path}a).
The OCP specification fixes host channels, banks, AXI transactions over UCIe, and ordering rules, with 16 channels, 16 dies, and 16 banks per die in its Grade-3 profile~\cite{ocp-hbf07}, but leaves NAND timing, retained read state, and sustainable media bandwidth open.
We account a read by four components (Fig.~\ref{fig:3d-nand-read-path}c, where Layer means WL): \ding{182}~unselected-WL precharge, \ding{183}~selected-WL precharge, \ding{184}~bit-line precharge and sensing, and \ding{185}~page-buffer latch and output.
As NAND sensing, decoder, and bit-line delays overlap~\cite{read-retry-asplos21,choi-nand-sensing20,kondo-nand-bl22,makino-nand-bl24}, these form an accounting hierarchy, not serial phases.
Retaining WL charge~\cite{lazy-discharge-mdat26}, the chips of Sec.~\ref{sec:model-read} skip \ding{182}--\ding{183} for a read to the WL last read by its bank and \ding{182} for another WL of the same block, and pay all four otherwise.

\subsection{Characterization and Design Requirements}\label{sec:req}

\begin{figure}[t]
  \centering
  \includegraphics[width=\columnwidth]{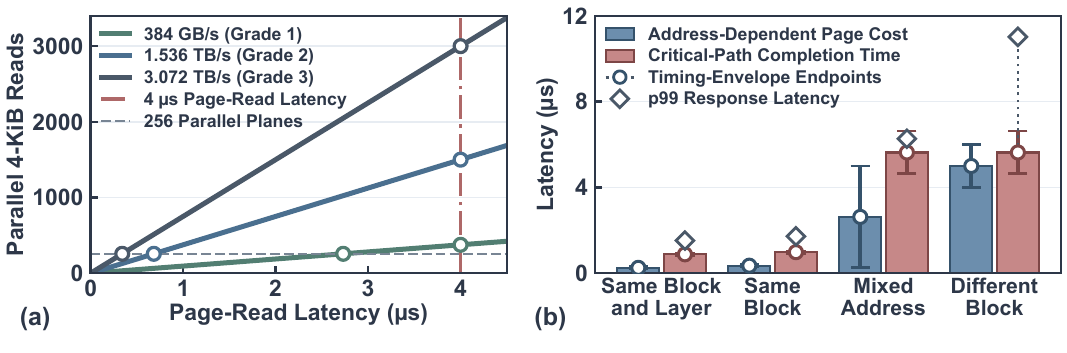}
  \vspace{-25pt}
  \caption{HBF service characterization.  (a)~Concurrent 4-KiB reads that the
  fixed-\tR model requires for each OCP grade.  (b)~At identical page balance, address history changes
  completion time and p99.}
  \vspace{-10pt}
  \label{fig:service-overview}
\end{figure}

\begin{figure*}[t]
  \centering
  \includegraphics[width=\textwidth]{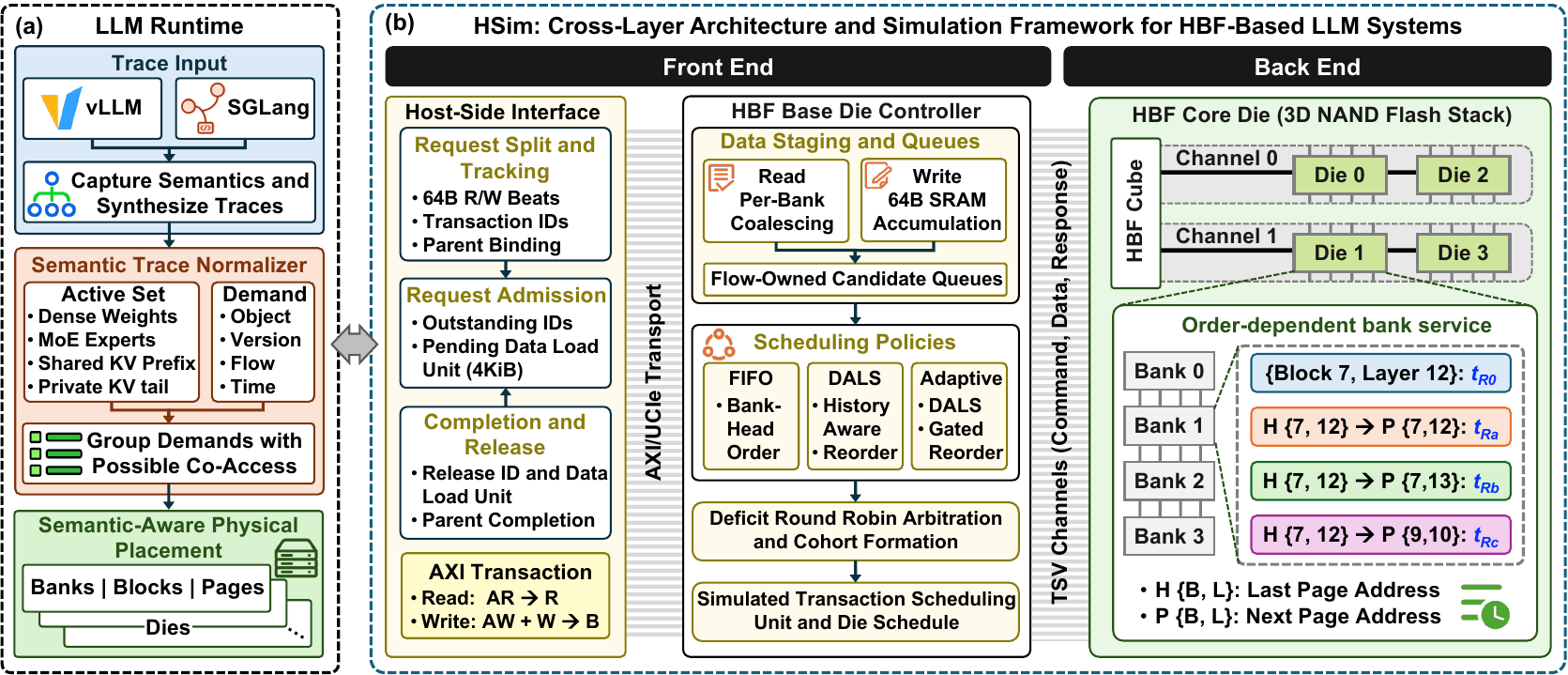}
  \vspace{-20pt}
  \caption{\sysname architecture as modeled by HSim.  (a)~LLM runtime traces are normalized into
  active-set demands that guide placement.  (b)~Host and base-die queues form
  multi-bank commands, and the core dies charge each read by the address
  history of its bank before returning completions.}
  \vspace{-15pt}
  \label{fig:hsim-architecture}
\end{figure*}

We characterize HBF service in the OCP Grade-3 organization and derive four requirements (R1--R4), against which Table~\ref{tab:prior-models} rates prior work.
Fig.~\ref{fig:service-overview}a shows that, with 16 banks per die, the 3.072-TB/s link of Grade~3 is reachable only if the mean read latency falls to about 341\ns, which only same-WL reads provide.
Fig.~\ref{fig:service-overview}b fixes a 2-MiB manifest, its arrivals, all 256 banks, and two pages per bank, and changes only address history.
Completion time then varies by 5--8$\times$ and p99 latency rises from 1.52 to 11.02\us, whereas a fixed-\tR model gives every case the same service, so the model must charge each read by the state that its bank retains (R1).

Retained state pays off only if cohorts stay full.
Since a cohort pays its slowest member, a schedule that removes cross-block reads by splitting cohorts can lower bandwidth, so modeling and scheduling must account for cohort service on the critical die (R2).
Reuse and cohort fill are set by LLM structure lost across block interfaces, such as layer order, immutable experts and KV prefixes, router decisions, and request flows, and placement alone changes bandwidth by more than an order of magnitude for the same bytes, so placement and scheduling must use these semantics (R3).
Finally, captured serving arrivals can hide media gains that all-ready loads expose, so evaluation must separate media service from interface, admission, and application arrivals (R4).

\begin{table}[t]
  \centering\footnotesize
  \caption{Representative HBF and flash studies, rated against R1--R4, where
  \cfull, \chalf, and \cnone\ denote met, partly met, and not met.}
  \vspace{-5pt}
  \label{tab:prior-models}
  \setlength{\tabcolsep}{3pt}
  \begin{tabular*}{\linewidth}{@{\extracolsep{\fill}}l l c c c c@{}}
    \toprule
    Study & NAND read model & R1 & R2 & R3 & R4 \\
    \midrule
    MQSim~\cite{mqsim-fast18} & Page-type-aware & \cnone & \chalf & \cnone & \chalf \\
    H3~\cite{h3-cal26} & Fixed-latency tier (20\us) & \cnone & \cnone & \chalf & \cnone \\
    FlashAccel~\cite{flashaccel-arxiv26} & Fixed-\tR (4\us), hyperpage & \cnone & \chalf & \cfull & \cnone \\
    DASH~\cite{dash-arxiv26} & Fixed-\tR (3\us), page-wave & \cnone & \chalf & \cfull & \cfull \\
    HBF Sucks?~\cite{hbf-sucks-arxiv26} & Fixed/swept-\tR & \cnone & \cnone & \chalf & \cfull \\
    HBFSim~\cite{hbfsim-arxiv26} & Page-type-aware (MQSim) & \cnone & \chalf & \chalf & \chalf \\
    \midrule
    \textbf{\sysname (ours)} & \textbf{Geometry- and history-aware} & \cfull & \cfull & \cfull & \cfull \\
    \bottomrule
  \end{tabular*}
  \vspace{-15pt}
\end{table}

\subsection{Prior Work}\label{sec:prior}

The HBF studies in Sec.~\ref{sec:intro} range from capacity and design-space analyses to detailed models of GPU timing, links, and bandwidth ceilings~\cite{dash-arxiv26,hbf-sucks-arxiv26}, yet all charge NAND reads with fixed or swept latencies (Table~\ref{tab:prior-models}).
Concurrent simulators couple flash models with real~\cite{hbfsim-arxiv26} or simulated GPUs~\cite{hbf-sim-arxiv26}, tier HBM and HBF~\cite{hbfsim-racs26}, or detail OCP device resources~\cite{hbf-eventlab-arxiv26,hbf-des-arxiv26}, but reuse at most buffered pages, whereas \sysname models which WL and block state a read reuses and how placement and scheduling change it.
MQSim, FLIN, and Sprinkler model and schedule multi-queue SSDs~\cite{mqsim-fast18,flin-isca18,sprinkler-hpca14}, and read-retry, lazy discharge, and melded pages exploit NAND read state~\cite{read-retry-asplos21,lazy-discharge-mdat26,melded-pages-hotstorage20}, but behind narrow host interfaces that hide media history.
Mooncake, IMPRESS, Bidaw, and SolidAttention decide which KV state to retain or fetch~\cite{mooncake-fast25,impress-fast25,bidaw-fast26,solidattention-fast26}, GeminiFS gives GPUs file access to NVMe~\cite{geminifs-fast25}, and TAMER levels HBF wear~\cite{tamer-arxiv26}, but none models read service.

\section{HSim: History-Aware HBF Service Model}\label{sec:model}

HSim is the service model and simulator of \sysname (Fig.~\ref{fig:hsim-architecture}).  It charges each read by
the state that its bank retains (R1), each cohort by its slowest member on the
critical die (R2), and each request by its host and base-die path (R4).

\subsection{Read-Class Model}\label{sec:model-read}

An address $a=(b,w,p)$ names a block, a WL, and a page slot, and the
bank-local history $h=(b',w')$ records the previous read of the bank.  With
$t_1$--$t_4$ the four components of Fig.~\ref{fig:3d-nand-read-path}c,
the read latency ($t_{Ra}$, $t_{Rb}$, and $t_{Rc}{=}t_{R0}$ there) is
{\setlength{\abovedisplayskip}{5pt}\setlength{\belowdisplayskip}{5pt}\begin{equation}
L(a\mid h)=
\begin{cases}
t_3+t_4, & b=b' \land w=w',\\[-2pt]
t_2+t_3+t_4, & b=b' \land w\ne w',\\[-2pt]
t_1+t_2+t_3+t_4, & h=\bot \lor b\ne b'.
\end{cases}
\label{eq:stage-latency}
\end{equation}}%
Silicon characterization of SLC-mode 3D NAND chips with more than 200 layers,
whose consecutive reads keep WLs charged, gives access times (\ding{182}--\ding{185}) of about
250\ns, 350\ns, and 4--6\us for same-WL, same-block, and cross-block reads.
We adopt 250\ns/350\ns/5\us as the representative point
($t_1{=}4.65$\us, $t_2{=}100$\ns, $t_3{+}t_4{=}250$\ns) and report headline results
over a $\pm$50-ns sensitivity range and the 4--6\us spread.

\subsection{Cohort Service on the Critical Die}\label{sec:model-cohort}

A cohort $g$ holds at most one \emph{address-compatible} page (same $w$, $p$) per bank of die $d$ and pays its slowest
member's latency.  For placement and issue order $\pi$, service time is
\begin{equation}
T(\pi)=\max_d\sum_{g\in\mathcal{G}_d}\Bigl(t_{\mathrm{cmd}}+t_{\mathrm{RB}}+\max_{p\in g}L(a_p\mid h_p)\Bigr),
\label{eq:service-balance}
\end{equation}
where $\mathcal{G}_d$ is the ordered cohort sequence of die $d$ under $\pi$,
$a_p$ and $h_p$ are the address and history of member $p$ at issue, and $t_{\mathrm{cmd}}=290$\ns and
$t_{\mathrm{RB}}=20$\ns are the command setup and ready/busy costs.  We call
the die that attains the maximum the \emph{critical die}.  With a constant
latency, full cohorts, and the command costs folded into $t_R$,
Eq.~\eqref{eq:service-balance} reduces to the fixed-\tR plane model
$T=t_R\max_p N_p$ of Sec.~\ref{sec:intro}, where $N_p$ is the number of
pages on plane $p$.  Otherwise, equal page counts do not imply equal work,
because history sets the latency of each member and cohort fill sets how many
pages share each command.  Placement and scheduling can thus shorten the
critical die by lowering the latency of its slowest members or by
issuing fewer cohorts.  As Eq.~\eqref{eq:service-balance} issues commands
serially, even same-WL cohorts take 560\ns, capping a Grade-3 stack at
1.87\,TB/s, although overlapping command issue with sensing, not modeled
here, could reach the link.

\subsection{Geometry and Amortization}\label{sec:geometry-timing}

Layer count changes both block-opening cost and the pages that
amortize it.  Let a block have $N_{\mathrm{WL}}$ WLs, scaling with
layer count, each holding $Q$ 4-KiB pages.  Since \ding{182} charges every
unselected WL, a fraction $\phi$ of $t_1$ scales with WL loading
$g(N_{\mathrm{WL}},Q)$, and the cross-block latency $t'_X$ and mean page
latency $\overline{t}$ of a retained-state block scan are
\begin{equation}
\begin{aligned}
t'_X&=t_2+t_3+t_4+t_1\bigl[(1-\phi)+\phi\, g(N_{\mathrm{WL}},Q)\bigr],\\
\overline{t}&=t_3+t_4+t_2/Q+(t'_X-t_2-t_3-t_4)/(N_{\mathrm{WL}}Q).
\end{aligned}
\label{eq:geometry}
\end{equation}
We set $t_1=3.65$\us at the conservative 4.00\us cross-block lower bound, with $\phi=1$ and
$g(N_{\mathrm{WL}},8)=N_{\mathrm{WL}}/232$, since the per-layer WL loading of
the characterized chips makes WL charging time grow linearly with layer count
at fixed drive current and bit-line parasitic.
Shrinking from 232 to 128 layers cuts $t'_X$ from 4.00 to 2.36\us, yet
$\overline{t}$ stays at 264.47\ns because cheaper block opening is amortized
over fewer pages.

\subsection{Simulator Architecture}\label{sec:model-sim}

HSim is an event-driven, transaction-level simulator with four layers
(Fig.~\ref{fig:hsim-architecture}).  The \emph{front end} converts vLLM and
SGLang KV-tier captures, exact MoE router traces, and synthetic controls into
\emph{ObjectDemand} records carrying identity, version, operation, extent, reuse class,
and placement hint, groups them into active-set snapshots, and maps them to
banks, blocks, and pages.  The \emph{host interface}
splits requests into 64-B AXI beats with per-(channel, port) outstanding
budgets, credit-limited UCIe transport with 5-B credits and 256-B flits, and
4-KiB data-load units reserved at admission and released on completion.  The
\emph{base die} coalesces reads into 4-KiB pages per bank, accumulates 64 write
beats in SRAM before \emph{program}, keeps flow-owned candidate queues, and runs the
scheduling policy and cohort formation.  In the \emph{core dies}, each of the
256 banks of a Grade-3 stack is one plane-level timing and history resource, whose reads
are charged by Eq.~\eqref{eq:stage-latency} under its issue-ordered history.  HSim omits
electrical UCIe behavior, analog variation, ECC, thermal effects, and the
read disturb, timeout, and PROGRAM/ERASE invalidation of retained state.

To separate media service from application arrivals (R4), HSim reports two
rates.  For a serving phase whose requests carry useful payload $U_i$, issue
time $I_i$, and completion $C_i$, the application bandwidth is
$B_{\mathrm{app}}=\sum_i U_i/(\max_i C_i-\min_i I_i)$, and the executable
media bandwidth is $B_{\mathrm{exec}}=\sum_i U_i/T_{\mathrm{media}}$, where
$T_{\mathrm{media}}$ is the ordered cohort makespan.  For address stream $A$,
history $H$, and placement and order $\pi$, the two are related to the arrival
rate $B_{\mathrm{arr}}$, admission rate $B_{\mathrm{adm}}$, and nominal link
bandwidth $B_{\mathrm{nom}}$ by
\begin{equation}
B_{\mathrm{app}}\le\min\bigl(B_{\mathrm{arr}},B_{\mathrm{adm}},B_{\mathrm{nom}},B_{\mathrm{exec}}(A,H,\pi)\bigr).
\label{eq:bandwidth-envelope}
\end{equation}
More stacks or better scheduling cannot lift $B_{\mathrm{app}}$ above the
issue rate of the runtime, and HSim reports which term binds.

\section{LLM-Aware Placement and Scheduling}\label{sec:codesign}

On top of HSim, \sysname co-designs an LLM-aware layout, which decides where read-mostly data are written, and a scheduler, which decides the order of queued pages, to reuse retained NAND state (R3) without shrinking cohorts (R2).

\subsection{LLM-Aware Data Layout}\label{sec:codesign-layout}

\begin{figure}[t]
  \centering
  \includegraphics[width=\columnwidth]{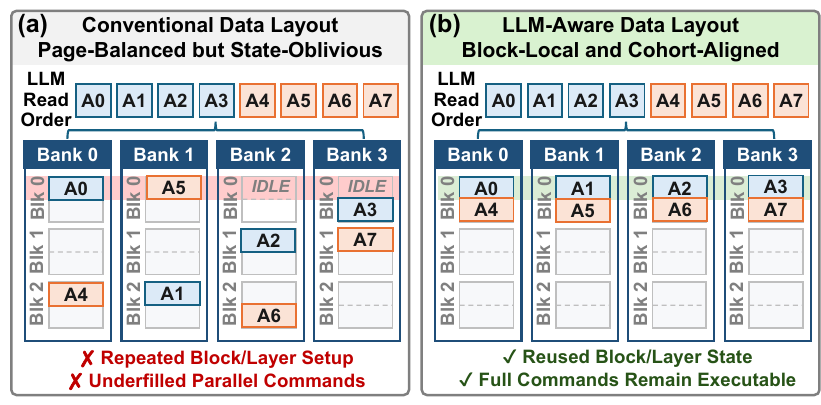}
  \vspace{-25pt}
  \caption{Data layout at equal page balance.  (a)~A page-balanced but
  state-oblivious layout repeats block setup and scatters co-accessed pages.
  (b)~The LLM-aware layout keeps successors block-local in full cohorts.}
  \vspace{-15pt}
  \label{fig:layout-contract}
\end{figure}

LLM serving exposes structure that block interfaces discard, and HSim carries it in ObjectDemand records.
When read-mostly data are written, at model load or when a prefix version freezes, the layout keeps likely successors on the same WL or block and aligns co-accessed pages across the banks of a die into full cohorts (Fig.~\ref{fig:layout-contract}).
Dense weights follow layer order, shared KV prefixes are packed and striped into cohorts, and offline-profiled expert coactivation guides expert separation and replication, while mutable KV tails stay in the write path until they freeze.
At read time, requests carry flow identity and router readiness, so the base die can charge shared commands to flows and issue MoE prefetches only after the predecessor router selects the experts, without future routing knowledge.

\subsection{Device-Aware Locality Scheduling (DALS)}\label{sec:codesign-dals}

DALS runs in the base die and targets the per-member latency term of Eq.~\eqref{eq:service-balance}.
It looks ahead over the ready pages of each bank within a bound, forms flow-homogeneous candidate subsets $g$ that merge across bank-disjoint flows into an open die cohort $G$, and predicts the latency $\hat t_p$ of each member from Eq.~\eqref{eq:stage-latency} using completed bank history.
Across flows, which are independently scheduled request streams such as the reads of one request, it applies deficit round robin (DRR)~\cite{drr-sigcomm95}.
Whereas page-count DRR charges a flow $|g|$ for cohort $g$, DALS charges the increase in the critical latency of the open cohort $G$,
\begin{equation}
c_t(g)=\max\Bigl(0,\ \max_{p\in G\cup g}\hat t_p-\max_{p\in G}\hat t_p\Bigr),
\label{eq:dals-cost}
\end{equation}
adding a quantum $q=250$\ns to the deficit $D_f$ of the flow each round and subtracting $c_t(g)$ when $D_f\ge c_t(g)$, so sibling banks share one command debit instead of each paying a full read.
Within a flow, candidates are ranked by predicted locality, slack, and age, over-age requests bypass ranking, and demand reads precede prefetch and background writes, which may use at most 25\% of a port's outstanding budget.
With a 256-page queue per die, DALS keeps 66\,KiB of ready-page, bank-history, and flow state in the base die of a Grade-3 stack, which CACTI estimates at 0.196\,mm$^2$ and 0.545\,nJ per selection at 45\,nm.
A 16-way selection slice synthesized with Yosys on Nangate45 occupies 0.066\,mm$^2$ before routing and clocking, totaling 1.05\,mm$^2$ when replicated across 16 dies or 0.066\,mm$^2$ when time-shared in 400\ns, and its 25-ns critical path is well below the 560-ns minimum cohort interval.

\subsection{Reorder Gates}\label{sec:codesign-gates}

By Eq.~\eqref{eq:service-balance}, a reorder pays off only if it shortens the critical die by replacing slow members or issuing fewer cohorts, and DALS offers two optional gates that encode these conditions.
The cohort-width gate admits a reordered candidate only if it is at least as wide as the widest cohort that FIFO order can currently issue on its die and its complete command cost per useful page, $(\max_{p\in g}\hat t_p+t_{\mathrm{cmd}}+t_{\mathrm{RB}})/|g|$, is strictly lower than that of the cheapest such FIFO command, so reordering never trades cohort width for locality.
The repeat-support gate, which defines adaptive DALS, lets a candidate displace the FIFO head of a bank only if every displaced head would be a cross-block read, the replacement is a same-block read or better, and its block has repeat support of at least two command groups and 25\% of its die-local demand class. Otherwise, FIFO order is kept, and starvation advances FIFO heads rather than relaxing the conditions.

\section{Evaluation}\label{sec:evaluation}

We first describe the experimental setup and then evaluate the HSim service model, DALS, the trade-off between locality and cohort fill, and system-level implications.

\subsection{Experimental Setup}\label{sec:method}

\begin{table}[t]
  \centering\footnotesize
  \caption{Evaluated configuration with sensitivity ranges.}
  \vspace{-5pt}
  \label{tab:config}
  \setlength{\tabcolsep}{3pt}
  \begin{tabular*}{\linewidth}{@{\extracolsep{\fill}}l l l@{}}
    \toprule
    Parameter & Value & Source \\
    \midrule
    Organization & 16 channels; 16 dies $\times$ 16 banks & OCP~\cite{ocp-hbf07} \\
    Link bandwidth & 3.072\,TB/s & OCP~\cite{ocp-hbf07} \\
    Page / WL & 4\,KiB; 8 pages/WL & chip-derived \\
    Block / die & 232 WLs/block; 32\,GiB/die & chip-derived \\
    Same-WL read & 250\ns\ [200,\,300] & chip-derived \\
    Same-block read & 350\ns\ [300,\,400] & chip-derived \\
    Cross-block read & 5\us\ [4,\,6] & chip-derived \\
    WL / BL capacitance & 3\,pF/layer / 20\,fF & chip-derived \\
    Page program & 75\us\ per 16-bank cohort & chip-derived \\
    \bottomrule
  \end{tabular*}
  \vspace{-15pt}
\end{table}

Controls, which fix addresses, arrivals, and page balance, comprise a 2-MiB manifest, an eight-request exact-order control, and a 768-request stress.
KV traces record each KV-tier request of pinned vLLM~\cite{vllm-sosp23} and SGLang~\cite{sglang-arxiv23} serving Qwen2.5-7B-Instruct on an NVIDIA H20. An eight-request vLLM episode issues 384 reads totaling 336\,MiB, scaled by 1/5/6$\times$ under dense, 4-block-interleaved, and 64-block fragmented placement, and a 768-token SGLang reload reads 47 immutable 16-token KV objects (the 48th is written), totaling 41.1\,MiB in 10{,}528 pages in one synchronous batch.
MoE traces contain the exact top-4 routes of Qwen1.5-MoE for twelve 512-token requests.
We replay each trace as captured, including the host file-system path that HBF would replace, and in an \emph{all-ready} mode with all requests ready at time zero.

The configuration in Table~\ref{tab:config} keeps the per-WL capacity and plane-level parallelism of the characterized chips but regroups each WL into eight 4-KiB pages to match the host data-load unit, and its \emph{program} time affects only writes, since all policy replays are read-only.
Baselines are FIFO, page-count DRR, and a FlashAccel-style fixed-\tR configuration with 4\us reads~\cite{flashaccel-arxiv26}, compared against \emph{static} (ungated), \emph{cohort-width}, and \emph{adaptive} (repeat-support) DALS.
All controlled, footprint-matrix, and multi-stack runs use the 5\us representative cross-block read of Table~\ref{tab:config}, while the single-stack runtime window replays in Sec.~\ref{sec:eval-dals} conservatively use its 4\us lower bound.

Lacking HBF silicon, we check HSim in three ways.
Link-only streams reach the nominal 384\,GB/s, 1.536\,TB/s, and 3.072\,TB/s of Grades~1--3, and aligned writes reach 98.2--99.2\% of the \emph{program} roof.
An independent max-plus model of per-die cohort finish times, calibrated on six scale-1 cases, predicts twelve held-out scale-5/6 KV replays with mean completion errors of 0.29\%, 1.21\%, and 22.6\% for dense, block-interleaved, and fragmented placement, the last caused by dynamic cohort formation.
Every run also checks request status, byte conservation, queue drain, and the applicable roof.

\begin{figure}[t]
  \centering
  \includegraphics[width=\columnwidth]{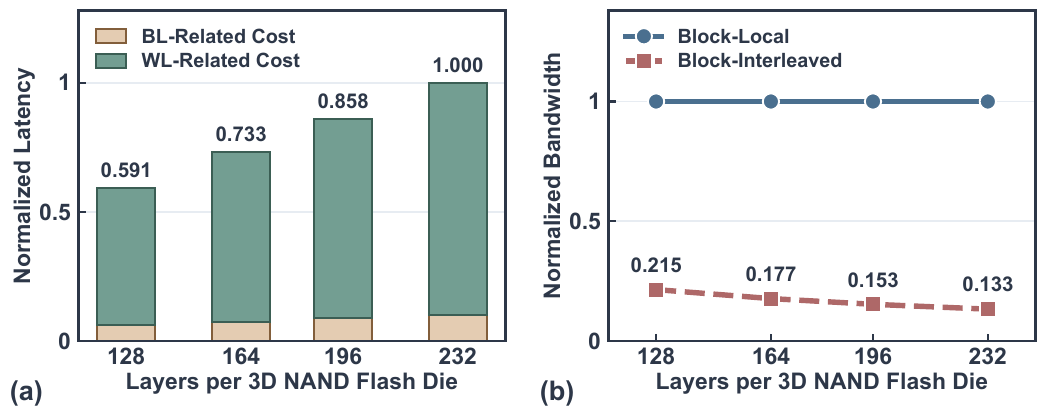}
  \vspace{-20pt}
  \caption{Layer scaling at $Q=8$ and $\phi=1$.  (a)~Cross-block latency.
  (b)~Bandwidth bound normalized to 232-layer block-local service, assuming
  full cohorts on all banks and the serial command issue of Eq.~\eqref{eq:service-balance}.}
  \label{fig:geometry}
  \vspace{-10pt}
\end{figure}

\begin{figure}[t]
  \centering
  \includegraphics[width=\columnwidth]{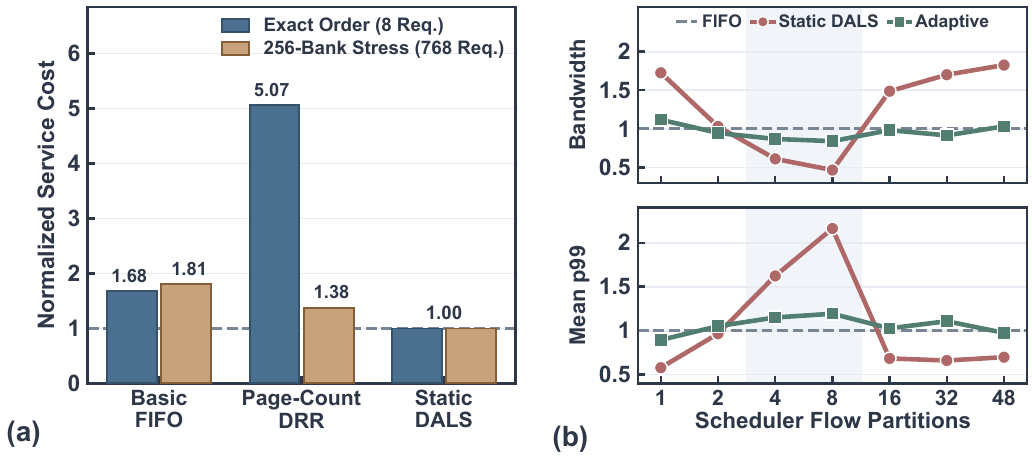}
  \vspace{-22pt}
  \caption{(a)~Service cost of each scheduler, normalized to static
  DALS.  (b)~Fixed 84-MiB KV footprint split into 1--48 flows, normalized to
  FIFO.}
  \label{fig:dals}
  \vspace{-21pt}
\end{figure}

\begin{figure*}[t]
  \centering
  \includegraphics[width=\textwidth]{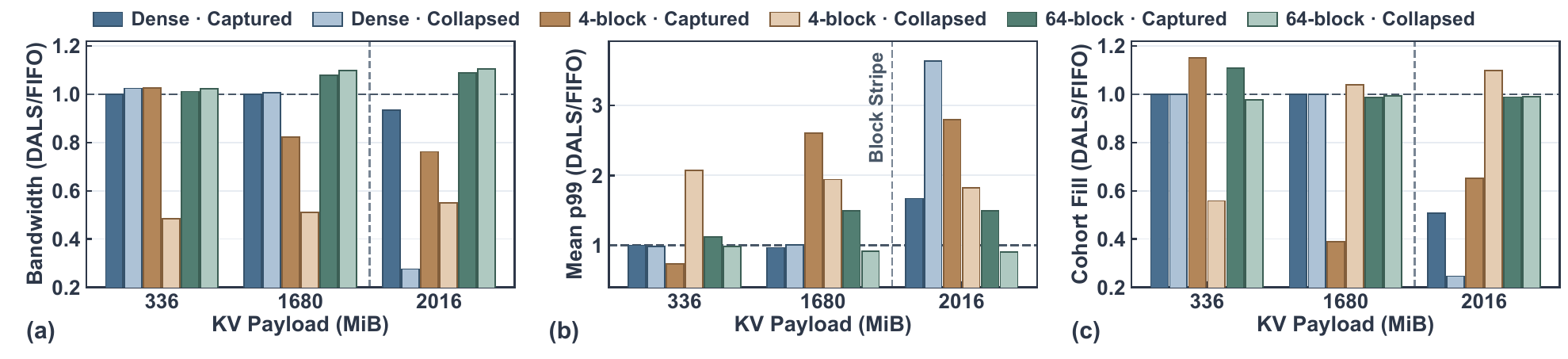}
  \vspace{-24pt}
  \caption{Static DALS relative to FIFO across the 1,856-MiB block stripe (one block per bank) for
  dense, 4-block, and 64-block placement under captured and all-ready
  (collapsed) arrivals.  (a)~Bandwidth.  (b)~Mean p99.  (c)~Cohort fill.  Lost
  fill can outweigh fewer block switches.}
  \label{fig:kv-footprint}
  \vspace{-19pt}
\end{figure*}

\subsection{Service Model Analysis}\label{sec:eval-model}

History and placement shape HBF service even at identical page balance.
The 5--8$\times$ completion range of Fig.~\ref{fig:service-overview}b spans the timing ranges of Table~\ref{tab:config}, with 6.40$\times$ at the representative point and 3.9$\times$ with a 3\us cross-block read.
At scale~6, all-ready FIFO replays of the same 2{,}016\,MiB reach 747.6, 246.8, and 30.8\,GB/s under dense, 4-block-interleaved, and fragmented placement, a 24$\times$ spread.
Dense placement incurs more different-block reads than 4-block interleaving (15.8\% vs.\ 2.3\%) but sustains 2.7--3.1$\times$ the latter's bandwidth at all 3$\times$3 timing corners because it keeps cohorts full and dies balanced.
A fixed-\tR model cannot rank such placements, since it gives all page-balanced mappings identical service.

Applying Eqs.~\eqref{eq:service-balance} and~\eqref{eq:geometry} to 128--232 layers, Fig.~\ref{fig:geometry} shows that faster block opening cannot replace locality.
Shrinking from 232 to 128 layers cuts cross-block latency by 41\%, yet a Grade-3 stack reading full, block-local cohorts stays bounded at 1.83\,TB/s, as the cheaper opening is amortized over fewer pages.
Block-interleaved placement, which pays this latency on every read, climbs only from 0.133 to 0.215 of that bound, leaving the block-local bound 4.65--7.50$\times$ higher.

\subsection{Scheduling Effectiveness}\label{sec:eval-dals}

Charging media work by Eq.~\eqref{eq:dals-cost}, not page count, lets static DALS find near-optimal orders on both controls (Fig.~\ref{fig:dals}a).
On the eight-request control, it matches the best of all $8!$ issue orders, whereas FIFO and page-count DRR cost 1.68$\times$ and 5.07$\times$ as much.
On the 768-request stress, it reaches 1.053$\times$ the locality lower bound, where they cost 1.81$\times$ and 1.38$\times$ as much as DALS.
It stays oracle-optimal up to a 1\us quantum but costs 2.35$\times$ at 2.5\us and 5.07$\times$ at 5\us, as coarse quanta, like page counts, blur fast hits and cross-block misses.

Static DALS pays off where FIFO leaves cross-block reads to remove (Fig.~\ref{fig:dals}b).
It removes 48--72\% of them at 1 and 16--48 flows to reach 1.49--1.83$\times$ FIFO bandwidth, but adds 50\% and 90\% more at 4 and 8 flows, mostly block-local under FIFO, and falls to 0.61$\times$ and 0.47$\times$.
Adaptive DALS lifts this worst case to 0.84$\times$ and cuts the 8-flow p99 penalty from 2.16$\times$ to 1.19$\times$, but forfeits most of the 16--48-flow gain.

The cohort-width gate pays off most where FIFO scatters compatible pages.
On the captured SGLang batch, interleaved object beats spread them across bank heads and hold FIFO to 25\% cohort fill, but the gate gathers them within its 16-page lookahead, raising fill to 82\% and bandwidth from 252.8 to 688.2\,GB/s (2.72$\times$), and gains 1.13--1.27$\times$ on all-ready MoE expert loads.
Under captured vLLM arrivals, the 12.6-ms issue span holds all policies within 0.05\%, while all-ready windows leave no cross-block reads to remove and the gate loses 0.8--6.8\% by enlarging the most-loaded die.
HSim's cross-block, cohort, and per-die counters predict these outcomes.

\subsection{Locality versus Cohort Fill}\label{sec:eval-fill}

Lost cohort fill can outweigh the cross-block reads that reordering removes.
Fig.~\ref{fig:kv-footprint} sweeps the KV footprint across the block stripe (one block per bank) with 18 FIFO / static-DALS pairs.
At dense scale~6 with all requests ready, static DALS removes 64.5\% of cross-block reads, yet NAND commands rise by 306.7\% and fill drops from 16.00 to 3.93 pages/command, so bandwidth falls from 747.6 to 205.9\,GB/s (0.275$\times$) and mean p99 rises by 3.64$\times$.
Fragmented placement instead gains up to 1.10$\times$ at scales 5--6, where static DALS removes 11--13\% of cross-block reads while keeping command count within 1.4\%.
Under 4-block placement, DALS falls to 0.48--0.82$\times$ FIFO by adding 16--82\% of cross-block reads, so every loss either adds cross-block reads or inflates commands by at least 97\%.
Placement should thus keep cohorts full first. No DALS variant wins everywhere: static DALS pays off if it removes cross-block reads without splitting cohorts, the cohort-width gate if FIFO scatters compatible pages, and FIFO once placement is block-local with full cohorts.

\subsection{System-Level Implications}\label{sec:eval-system}

\begin{figure}[t]
  \centering
  \includegraphics[width=\columnwidth]{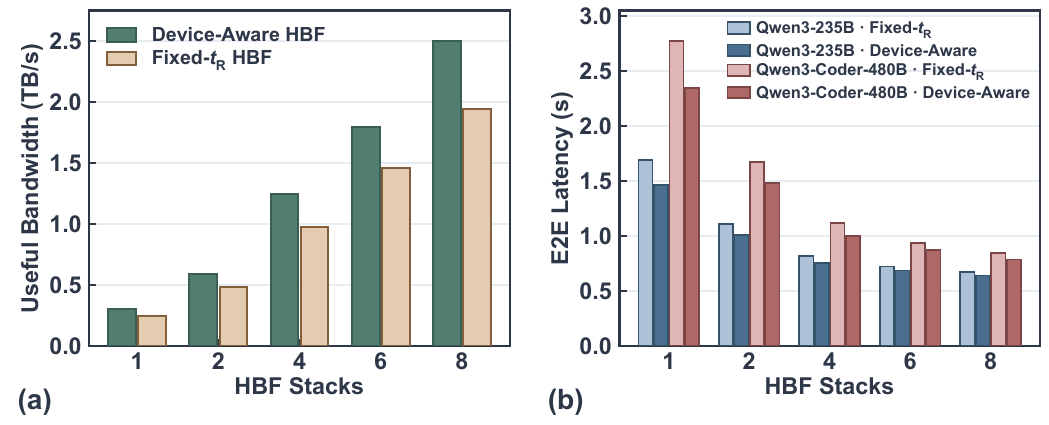}
  \vspace{-20pt}
  \caption{Independent-stack projection.  (a)~Useful HBF throughput.
  (b)~End-to-end latency for batch-one, 4,096-token Qwen3-235B and
  Qwen3-Coder-480B.  Shared-fabric contention is excluded.}
  \label{fig:multistack}
  \vspace{-15pt}
\end{figure}

Application arrivals often bind before the media.
Striping the captured vLLM episode across 1--8 independent stacks raises bandwidth only from 27.57 to 27.87\,GB/s because its 12.6-ms issue span dominates Eq.~\eqref{eq:bandwidth-envelope}, and MoE replays with 5-ms layer waves stay near 14.4\,GB/s.
When all eight selected tokens are ready, application bandwidth $B_{\mathrm{app}}$ instead scales from 301.5\,GB/s on one stack to 2.324\,TB/s on eight (7.71$\times$).
Coactivation-aware expert placement cuts read commands by 5.6\% and mean p50 latency by 39.4\%, and post-router prefetch hits 24.3\% of expert selections without readiness violations.

Where the media binds, added stacks pay off in bandwidth and latency.
Fig.~\ref{fig:multistack} feeds HSim multi-stack media rates into LLMCompass~\cite{llmcompass-isca24} demand across seven models, three contexts, and three batch sizes, assuming independent stacks.
The media bandwidth $B_{\mathrm{exec}}$ of these all-ready replays grows within 4\% of linear, from 0.301\,TB/s on one stack to 2.502\,TB/s on eight.
For batch-one, 4,096-token requests, six stacks cut the end-to-end latency of Qwen3-235B and Qwen3-Coder-480B, whose per-GPU footprints exceed an 80-GB HBM, by 2.14$\times$ and 2.70$\times$ over one, to 0.686 and 0.870\,s.
Fixed \tR underrates bandwidth by 17--22\% across 1--8 stacks and overstates six-stack latency by 5--8\%, so HBF tiers that exploit retained NAND state need about a fifth fewer stacks than it predicts.

\section{Conclusion}\label{sec:conclusion}

In this work, we propose \sysname, a cross-layer framework that rebuilds the HBF foundation with a silicon-grounded simulator, HSim, which charges each read by the WL and block state that its bank retains and each multi-bank cohort by its slowest page.
We further co-design an LLM-aware layout and DALS in the base die, which reuse retained NAND state without shrinking cohorts.
Evaluation shows that access history alone shifts completion time by 5--8$\times$ at identical page balance and that \sysname improves HBF bandwidth by up to 2.72$\times$ over FIFO, indicating its potential as a sound foundation for HBF-based next-generation AI infrastructure.

\bibliographystyle{IEEEtran}
\bibliography{references}

\end{document}